\pdfoutput=1
\PassOptionsToPackage{table,dvipsnames}{xcolor}

\documentclass[sigconf,nonacm]{acmart}

\setcopyright{none}

\usepackage[utf8]{inputenc}
\usepackage[T1]{fontenc}
\usepackage{amsmath}
\usepackage{xspace}
\usepackage{enumitem}
\usepackage{pifont}
\usepackage[normalem]{ulem}
\usepackage{comment}

\usepackage{graphicx}
\usepackage{array}
\usepackage{booktabs}
\usepackage{longtable}
\usepackage{tabularx}
\usepackage{tabularray}
\usepackage{calc}

\usepackage{tikz}
\usetikzlibrary{calc}
\usepackage{pgfplots}
\pgfplotsset{compat=1.18}
\usepgfplotslibrary{groupplots}

\usepackage{epigraph}
\usepackage{framed}
\usepackage[most]{tcolorbox}

\hypersetup{hidelinks}

\providecommand{\Description}[1]{}

\definecolor{testColor}{HTML}{814AB7}
\definecolor{testBrown}{HTML}{6D3C1F}
\definecolor{white}{HTML}{FFFFFF}
\definecolor{purple5}{HTML}{7209B7}
\definecolor{purple4}{HTML}{580966}
\definecolor{purple3}{HTML}{770C8A}
\definecolor{purple2}{HTML}{9410AB}
\definecolor{purple1}{HTML}{C6259E}
\definecolor{pink}{HTML}{F83A90}
\definecolor{orange2}{HTML}{FA7543}
\definecolor{orange1}{HTML}{FC9D22}
\definecolor{yellow}{HTML}{FDC500}
\definecolor{darkblue}{RGB}{0,0,139}
\definecolor{black}{RGB}{0,0,0}
\definecolor{centralfill}{HTML}{075B73}
\definecolor{presentfill}{HTML}{B8DDE3}

\newtcolorbox{keyInsightsBox}{
    enhanced,
    opacityback=0.75,
    colback=purple1!25!white,
    width=0.48\textwidth,
    colframe=white,
    arc=6mm,
    boxsep=2pt,
    top=1pt,
    bottom=1pt
}

\newcolumntype{Q}{>{\centering\arraybackslash}m{5.5mm}}

\title{My Code vs. Our Code: The Many Facets of Code Quality Across Individual and Team Contexts}

\author{Shwetha Srinath}
\affiliation{%
  \institution{Microsoft}
  \city{Mountain View}
  \country{USA}
}
\author{Alex Kyllo}
\affiliation{%
  \institution{Microsoft}
  \city{Redmond}
  \country{USA}
}
\author{Brian Houck}
\affiliation{%
  \institution{DX}
  \city{Seattle}
  \country{USA}
}
\authornote{This research was conducted while the author was at Microsoft.}

\renewcommand{\shortauthors}{Srinath et al.}

\begin{document}

\begin{abstract}
Code quality is fundamental to software engineering, yet its multidimensional nature makes it difficult to define and measure. As artificial intelligence (AI) expands our capacity to produce software, understanding which quality attributes are associated with desirable engineering outcomes becomes increasingly important. Drawing on an August 2024 survey of 497 software developers, we examine perceptions of code quality across eight dimensions at the individual and team levels, their relationships with perceived productivity and organizational outcomes, and their associations with AI usage. The quality attributes most strongly associated with perceived individual productivity differed from those most strongly associated with collective outcomes. For example, self-rated testability exhibited the weakest correlation with perceived individual productivity, whereas team-rated testability exhibited the strongest observed correlations with perceived organizational performance and organizational happiness. These findings suggest that quality attributes associated with individual productivity may differ from those associated with collective outcomes. Perceptions of team code quality were associated with a broader range of engineering outcomes than perceptions of individual code quality. We also identify a systematic self--team perception gap, with developers rating their own code more favorably on average across all eight dimensions. Our analysis reveals no statistically significant associations between AI usage and perceived code quality, providing a historical baseline for future research. These findings inform the development of multidimensional measurement and verification practices as software development becomes increasingly agentic.
\end{abstract}
\maketitle

% This file should include \begin{abstract} and \end{abstract}.
% If it already has those lines, do not add another pair here.
\section{Introduction}

Code quality is a fundamental component of software engineering and central to how developers define their professional identity. Quality-related tasks---such as writing reliable, maintainable code---are among the activities developers view as important and aligned with their sense of professional purpose \cite{choudhuri2026ai}. Developers spend a substantial portion of their workweek on activities supporting software quality, including debugging (9\%), architecting and designing systems (6\%), and code reviews (5\%), underscoring how central code quality is to the daily practice of software engineering \cite{kumar2025timewarp}.

Yet despite its significance, what constitutes ``quality'' in practice remains difficult to pin down. Formal models have identified numerous dimensions of software quality \cite{kitchenham1996elusive,nistala2019qualitymodels}, but how developers themselves perceive and prioritize these dimensions, and how those perceptions relate to productivity outcomes, is less well understood. Developers and managers reason about quality differently, often making trade-offs between quality and productivity in ways shaped by their roles, contexts, and values \cite{storey2022trade}. Moreover, many of the quality attributes that developers value are among those that are most difficult to objectively measure \cite{borstler2023developers}.

The emergence of artificial intelligence (AI) in software engineering makes this longstanding challenge increasingly important. AI-powered development tools have substantially expanded our capacity to produce code \cite{peng2023impact,cui2024productivity}, but increases in development speed do not necessarily translate into improvements in software quality. Industry data from the third quarter of 2026 reported a 75.5\% increase in complexity-adjusted pull request throughput over four quarters, while production stability metrics remained largely unchanged. The median quarter-over-quarter relative change in change failure rate shifted slightly upward, from 0\% to approximately +0.5\%, although this change was not statistically significant \cite{dx2026q3impact}. As the capacity to produce software increases, it becomes increasingly important that our capacity to evaluate and verify its quality keeps pace.

AI is also changing the nature of software development itself. As developers delegate more implementation work to AI agents, a growing part of their role involves exercising judgment over code they did not personally author. Recent research highlights the importance of developing this judgment alongside the expanded technical capabilities afforded by AI \cite{choudhuri2026boldly}. Understanding what constitutes high-quality code, which quality attributes are most closely associated with desirable engineering outcomes, and how developers evaluate the quality of others' contributions becomes particularly relevant in this changing landscape.

These questions expose several gaps in our understanding of code quality. If different quality dimensions have different relationships with productivity at the individual, team, and organizational levels, then the metrics organizations rely on may capture an incomplete picture of quality. Moreover, developers routinely evaluate both their own code and code written by their teammates, yet relatively little empirical work has examined whether these assessments align. Research in social psychology has long documented self-enhancement biases \cite{alicke1985selfevaluation}, but whether similar patterns manifest in how developers judge code quality, and which dimensions exhibit the largest differences, has received limited attention in software engineering.

To investigate these issues, we conducted a survey in August 2024 that yielded 530 responses, of which 497 were from software developers who actively write code. We examined developers' perceptions of code quality across eight dimensions, alongside their self-reported productivity, organizational outcomes, and use of AI tools. Our study addresses five research questions spanning three themes: (1) how different dimensions of perceived code quality relate to productivity and organizational outcomes, (2) how developers evaluate their own code relative to their team's, and (3) whether AI usage is associated with differences in perceived code quality at the individual and team levels.

We contribute an empirical, multidimensional analysis of code quality as experienced by developers, demonstrating that its relationship with perceived productivity varies by quality dimension and level of analysis, and documenting a systematic gap between how developers assess their own and their team's code quality. While our observations of AI usage reflect an earlier stage of AI adoption, our findings on the nature of perceived code quality provide an empirical foundation for informing how organizations measure, evaluate, and verify code quality as software development becomes increasingly agentic.
\section{Related Work}
\label{sec:related-work}

\subsection{Defining and Measuring Code Quality}

Software quality has been formally modeled for decades. McCall's quality model \cite{mccall1977factors} identified eleven quality factors spanning product operation, revision, and transition. Subsequent models, including the ISO/IEC 25010:2011 standard \cite{iso250102011}, further established software quality as a multidimensional construct. Despite the evolution of these models, translating abstract quality attributes into meaningful measurements remains challenging \cite{nistala2019qualitymodels}.

Kitchenham and Pfleeger \cite{kitchenham1996elusive} characterized software quality as an ``elusive target,'' highlighting disagreement among stakeholders over its definition and measurement. B{\"o}rstler et al. \cite{borstler2023developers} found that properties developers value, such as readability, structure, and comprehensibility, are particularly difficult to define and measure automatically. Similarly, Storey et al. \cite{storey2022trade} found that developers and managers define and trade off quality and productivity differently, reflecting their roles, contexts, and priorities.

While considerable research has explored metric-based approaches to measuring software quality \cite{pradhan2019qualitymetrics,jin2023qualitymeasurement}, our work takes a complementary approach by examining developers' perceptions across eight quality dimensions: security, readability, maintainability, robustness, performance, reliability, reusability, and testability.

\subsection{Measuring Developer Productivity}

Traditional approaches to measuring developer productivity often emphasized quantifiable outputs, such as lines of code and function points \cite{fenton1997metrics}. More recent frameworks recognize productivity as a multidimensional, sociotechnical construct shaped by individual, team, and organizational factors.

The SPACE framework \cite{forsgren2021space} identifies five dimensions of developer productivity: Satisfaction, Performance, Activity, Communication and Collaboration, and Efficiency. The DevEx framework \cite{noda2023devex} complements this perspective by examining the conditions under which developers work, emphasizing feedback loops, cognitive load, and flow state. Subsequent research has demonstrated associations between developer experience and outcomes at the individual, team, and organizational levels \cite{forsgren2024devex}.

At the organizational level, the DORA research program established measures of software delivery throughput and stability \cite{forsgren2018accelerate}. While these provide valuable system-level signals, they address different aspects of engineering performance than the developer-reported perceptions that are central to our study.

\subsection{Code Quality and Developer Productivity}

Although code quality and developer productivity have received considerable attention independently, their multidimensional relationship remains less well understood. Cheng et al. \cite{cheng2022quality} used panel and lagged-panel analyses at Google to provide evidence that improvements in perceived code quality precede improvements in perceived developer productivity. Dieste et al. \cite{dieste2017experience} investigated how different forms of developer experience relate to both code quality and programming productivity.

A complementary question concerns how developers assess their own contributions relative to those of others. Research in social psychology has documented self-enhancement biases, whereby individuals evaluate themselves more favorably than their peers \cite{alicke1985selfevaluation}. How such patterns manifest across different dimensions of code quality warrants further investigation.

Our study extends this body of research by examining relationships between specific dimensions of perceived code quality and engineering outcomes, distinguishing between perceptions of individual and team contributions.

\subsection{AI-Assisted Software Development}

Early research on AI-assisted development identified opportunities to accelerate software engineering tasks \cite{bird2023takingflight,peng2023impact,cui2024productivity}, while also highlighting challenges in understanding, editing, and debugging AI-generated code \cite{vaithilingam2022expectation}. Studies evaluating generated code have identified differences in quality across AI tools \cite{yetistiren2023evaluating}, and other research has explored developers' perceptions of AI's impact on code quality \cite{martinovic2025perceived}.

More recent work has emphasized how AI is changing the nature of developers' responsibilities, highlighting the importance of human judgment and the ability to verify delegated work \cite{choudhuri2026boldly,choudhuri2026guidelines}.

Our study complements these efforts by examining AI usage alongside a multidimensional assessment of perceived code quality and productivity, providing empirical insight into the quality attributes that developers associate with desirable individual, team, and organizational outcomes.
\section{Methodology}

To investigate the relationships between perceived code quality, developer productivity, and AI usage, we conducted a cross-sectional survey of software developers. Our study addresses the following research questions:

\begin{description}
    \item[RQ1.] How do different dimensions of perceived individual code quality relate to perceived individual productivity?
    \item[RQ2.] How do different dimensions of perceived team code quality relate to perceived team productivity and organizational outcomes?
    \item[RQ3.] How do developers' perceptions of their own code quality differ from their perceptions of their team's code quality?
    \item[RQ4.] How does individual AI usage relate to perceived individual code quality?
    \item[RQ5.] How does team AI adoption relate to perceived team code quality?
\end{description}

\subsection{Survey Design}

We administered an anonymous survey using Microsoft Forms in August 2024, drawing on the same survey instrument and dataset used in The SPACE of AI study \cite{houck2025space}. 

Participants were recruited through a combination of randomized sampling within Microsoft (approximately 3,500 invitations) and recruitment through professional networks. We received 482 internal responses (approximately 14\% response rate) and 48 external responses, with external participants representing more than 15 companies across industries and geographies.

To reduce potential priming effects, respondents first rated their agreement with four statements concerning individual productivity, team productivity, organizational performance, and organizational happiness:

\begin{itemize}
    \item I feel like I am productive at work.
    \item I feel like my team is productive at work.
    \item Our company is a high performing organization.
    \item I am happy working at my organization.
\end{itemize}

These outcomes were measured using five-point agreement scales. Respondents subsequently evaluated eight dimensions of code quality---security, readability, maintainability, robustness, performance, reliability, reusability, and testability---for both their own code and their team's code, yielding 16 quality items measured on five-point frequency scales ranging from never to always.

Finally, respondents reported whether they regularly used AI tools in their work. Regular AI users were additionally asked about their frequency of AI usage and the extent of AI adoption among their teammates.

The study underwent internal privacy and legal review at Microsoft. Survey responses were collected anonymously, and findings are reported in aggregate to protect participant privacy.

\subsection{Participants and Data Preparation}

The survey yielded 530 responses. We restricted our analysis to respondents who identified as software developers and reported writing code as part of their primary job responsibilities ($N=497$).

Descriptive statistics and correlation analyses used this full eligible sample. Paired comparisons, factor analysis, and regression analyses were further restricted to individual contributors ($N=486$), excluding respondents with direct people-management responsibilities.

Of these individual contributors, 364 reported regularly using AI tools and 122 did not. Respondents who did not regularly use AI were treated as a separate category in analyses of usage frequency, rather than being assumed to never use AI. The team AI adoption analysis was restricted to the 363 individual contributors who answered the corresponding question.

\subsection{Data Analysis}

We used Spearman rank correlations to examine the relationships between each dimension of perceived code quality and the relevant productivity and organizational outcome variables, accounting for the ordinal nature of the survey responses.

To investigate differences between perceptions of individual and team code quality, we conducted one-sided, paired Wilcoxon signed-rank tests \cite{wilcoxon1945individual} for each of the eight quality dimensions, applying Holm correction for multiple comparisons.

We conducted exploratory factor analysis on the Pearson correlation matrix of the 16 code quality items. Suitability for factor analysis was assessed using the Kaiser--Meyer--Olkin measure of sampling adequacy and Bartlett's test of sphericity \cite{bartlett1950tests,kaiser1974little,watkins2018exploratory}. Factors were extracted using the minimum residual (MINRES) method, with varimax rotation to improve interpretability. Factor retention was informed by the eigenvalue structure and scree plot, and respondent-level factor scores were estimated using the regression method.

We fitted proportional-odds ordinal logistic regression models \cite{agresti2010ordinal}, examining the Self Code Quality factor in relation to individual productivity, the Team Code Quality factor in relation to all four outcomes, and both factors jointly in relation to each outcome. Holm correction was applied to the eight predictor tests across the four combined-factor models.

To investigate individual AI usage, we fitted ordinal logistic regression models comparing regular and nonregular AI users across each self-perceived code quality dimension. We additionally fitted linear regression models using sequential (stairstep) contrasts to examine differences in quality factor scores between adjacent categories of individual AI usage frequency and team AI adoption. This approach allowed us to estimate differences between successive categories without assuming equal spacing between them.

Statistical inference used a significance threshold of $\alpha=0.05$. Analyses were conducted in Python using pandas, SciPy, statsmodels, and factor\_analyzer.
\section{Results}
\label{sec:results}

\subsection{Individual Code Quality and Productivity (RQ1)}
\label{sec:rq1}

\begin{figure}[t]
    \centering
    % Full survey; figure analysis N=497.
\begingroup
\definecolor{CQBlue}{HTML}{205B85}
\resizebox{\columnwidth}{!}{%
\begin{tikzpicture}
\definecolor{CQR1}{HTML}{70549A}
\definecolor{CQR2}{HTML}{D18B36}
\definecolor{CQR3}{HTML}{B8BDC5}
\definecolor{CQR4}{HTML}{73AFD0}
\definecolor{CQR5}{HTML}{205B85}
\begin{axis}[
xbar stacked,width=\columnwidth,height=.83\columnwidth,xmin=0,xmax=100,xtick={0,25,50,75,100},xticklabel={\pgfmathprintnumber{\tick}\%},ymin=.5,ymax=8.5,y dir=reverse,ytick={1,2,3,4,5,6,7,8},yticklabels={Security,Readability,Maintainability,Robustness,Performance,Reliability,Reusability,Testability},bar width=8pt,enlarge y limits=false,xmajorgrids,xlabel={Percentage of respondents},legend style={font=\scriptsize,at={(.5,-.24)},anchor=north,legend columns=3,draw=none},tick label style={font=\scriptsize},label style={font=\scriptsize}, axis line style={black!50},grid style={black!12},tick align=outside
]
\addplot[fill=CQR1,draw=black!24,line width=.2pt] coordinates {(0,1) (0,2) (0,3) (0,4) (0,5) (0,6) (0,7) (0.40241449,8)};
\addplot[fill=CQR2,draw=black!24,line width=.2pt] coordinates {(0,1) (0,2) (0.20120724,3) (0.40241449,4) (1.4084507,5) (0.40241449,6) (1.0060362,7) (1.8108652,8)};
\addplot[fill=CQR3,draw=black!24,line width=.2pt] coordinates {(8.4507042,1) (4.6277666,2) (8.8531187,3) (18.309859,4) (18.511066,5) (6.8410463,6) (16.498994,7) (16.498994,8)};
\addplot[fill=CQR4,draw=black!24,line width=.2pt] coordinates {(56.539235,1) (46.478873,2) (51.307847,3) (53.722334,4) (54.325956,5) (58.350101,6) (48.692153,7) (45.070423,8)};
\addplot[fill=CQR5,draw=black!24,line width=.2pt] coordinates {(35.01006,1) (48.89336,2) (39.637827,3) (27.565392,4) (25.754527,5) (34.406439,6) (33.802817,7) (36.217304,8)};\legend{Never,Rarely,Sometimes,Often,Always}
\end{axis}
\end{tikzpicture}%
}
\endgroup
    \caption{Developer responses to the frequency scale item, ``How often is the following statement true about the code you write?'' shown as percentages across frequency options ($N=497$).}
    \Description{Stacked horizontal bars show the frequency distributions for eight self-rated code quality dimensions. Often and always together exceed 80 percent for every dimension.}
    \label{fig:self-code-quality}
\end{figure}
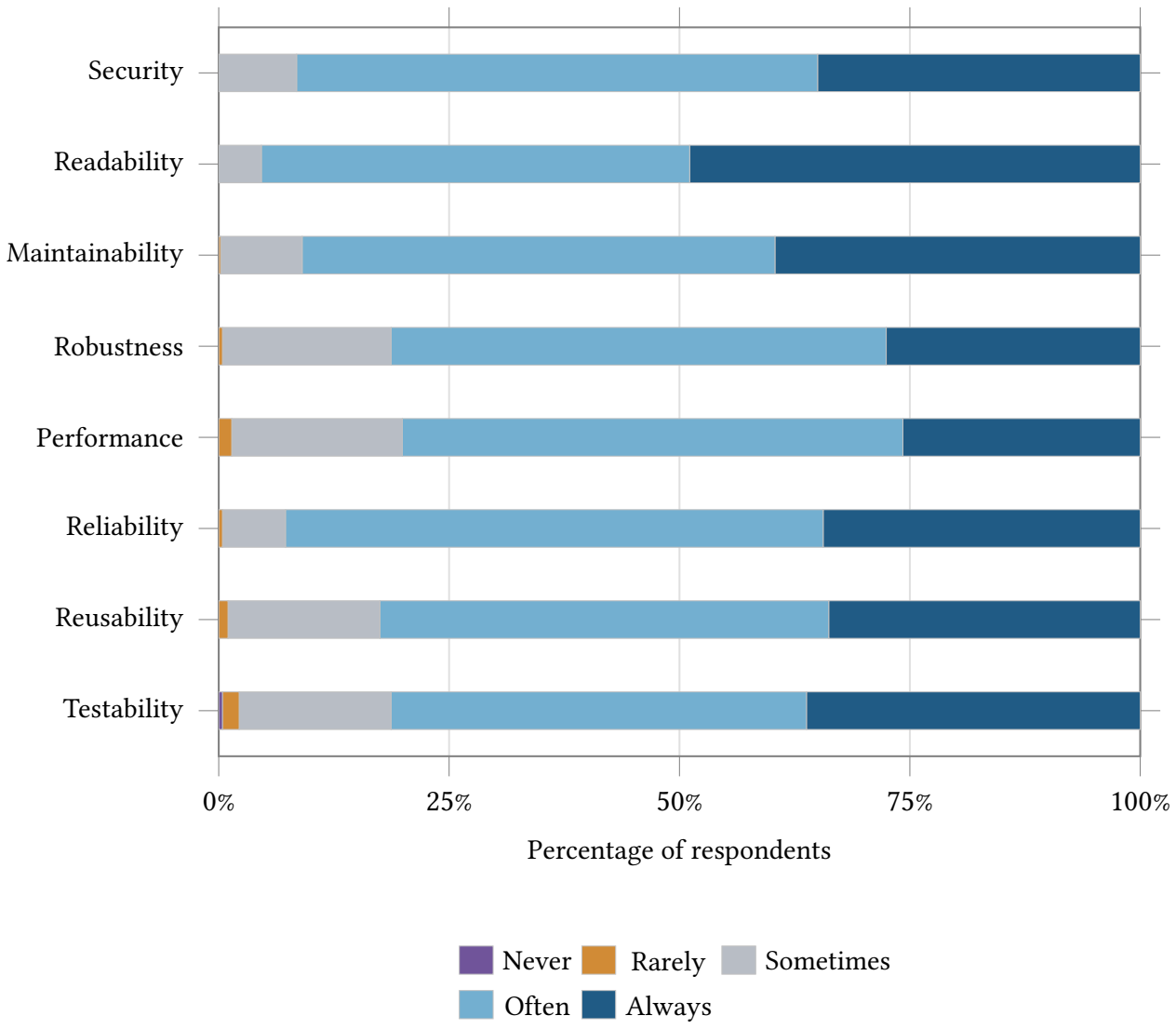

Developers reported high confidence in the quality of their own code (Figure~\ref{fig:self-code-quality}). Across all eight dimensions, more than 80\% of respondents reported that their code ``often'' or ``always'' exhibited the corresponding quality attribute. For example, 92\% reported that their code was secure and 95\% that it was readable at these frequencies.

All eight dimensions of perceived individual code quality were positively correlated with perceived individual productivity (Table~\ref{tab:self-quality-correlations}). Reliability, reusability, and robustness exhibited the strongest observed correlations ($\rho=0.25$), while readability ($\rho=0.19$) and testability ($\rho=0.13$) exhibited the weakest.

\begin{table}[t]
    \caption{Spearman rank correlations between individual code quality dimensions and perceived individual productivity ($N=497$).}
    \label{tab:self-quality-correlations}
    \centering
    \begin{tabular}{@{}lc@{}}
        \toprule
        Code Quality Dimension & \shortstack{Individual\\Productivity ($\rho$)} \\
        \midrule
        Maintainability & 0.23 \\
        Performance & 0.23 \\
        Readability & 0.19 \\
        Reliability & 0.25 \\
        Reusability & 0.25 \\
        Robustness & 0.25 \\
        Security & 0.23 \\
        Testability & 0.13 \\
        \bottomrule
    \end{tabular}
\end{table}

\subsection{Team Code Quality and Engineering Outcomes (RQ2)}
\label{sec:rq2}

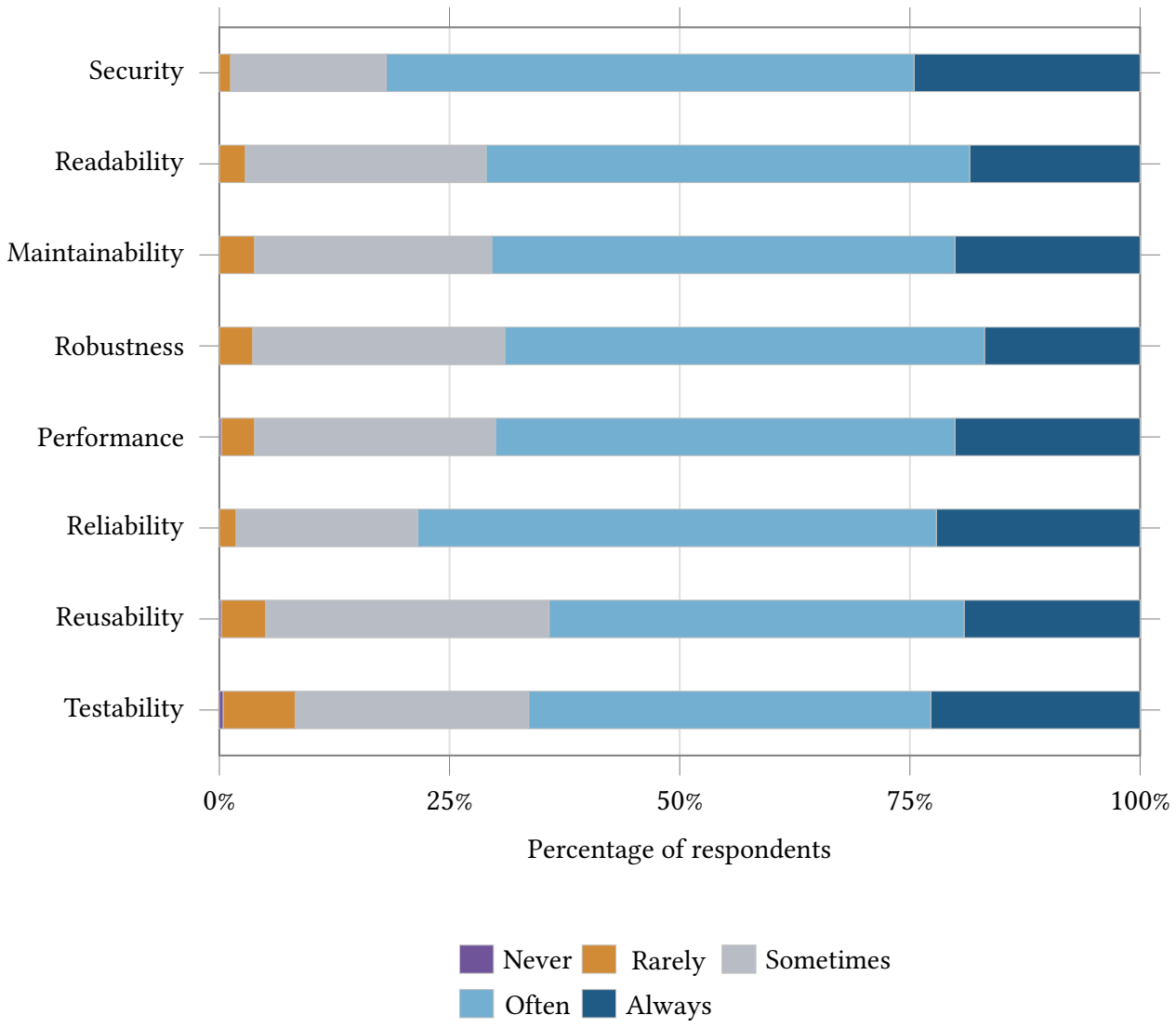
\begin{figure}[t]
    \centering
    % Full survey; figure analysis N=497.
\begingroup
\definecolor{CQBlue}{HTML}{205B85}
\resizebox{\columnwidth}{!}{%
\begin{tikzpicture}
\definecolor{CQR1}{HTML}{70549A}
\definecolor{CQR2}{HTML}{D18B36}
\definecolor{CQR3}{HTML}{B8BDC5}
\definecolor{CQR4}{HTML}{73AFD0}
\definecolor{CQR5}{HTML}{205B85}
\begin{axis}[
xbar stacked,width=\columnwidth,height=.83\columnwidth,xmin=0,xmax=100,xtick={0,25,50,75,100},xticklabel={\pgfmathprintnumber{\tick}\%},ymin=.5,ymax=8.5,y dir=reverse,ytick={1,2,3,4,5,6,7,8},yticklabels={Security,Readability,Maintainability,Robustness,Performance,Reliability,Reusability,Testability},bar width=8pt,enlarge y limits=false,xmajorgrids,xlabel={Percentage of respondents},legend style={font=\scriptsize,at={(.5,-.24)},anchor=north,legend columns=3,draw=none},tick label style={font=\scriptsize},label style={font=\scriptsize}, axis line style={black!50},grid style={black!12},tick align=outside
]
\addplot[fill=CQR1,draw=black!24,line width=.2pt] coordinates {(0,1) (0,2) (0,3) (0,4) (0.20120724,5) (0,6) (0.20120724,7) (0.40241449,8)};
\addplot[fill=CQR2,draw=black!24,line width=.2pt] coordinates {(1.2072435,1) (2.8169014,2) (3.8229376,3) (3.6217304,4) (3.6217304,5) (1.8108652,6) (4.8289738,7) (7.8470825,8)};
\addplot[fill=CQR3,draw=black!24,line width=.2pt] coordinates {(16.901408,1) (26.156942,2) (25.754527,3) (27.364185,4) (26.156942,5) (19.71831,6) (30.784708,7) (25.352113,8)};
\addplot[fill=CQR4,draw=black!24,line width=.2pt] coordinates {(57.344064,1) (52.515091,2) (50.301811,3) (52.112676,4) (49.899396,5) (56.338028,6) (45.070423,7) (43.661972,8)};
\addplot[fill=CQR5,draw=black!24,line width=.2pt] coordinates {(24.547284,1) (18.511066,2) (20.120724,3) (16.901408,4) (20.120724,5) (22.132797,6) (19.114688,7) (22.736419,8)};\legend{Never,Rarely,Sometimes,Often,Always}
\end{axis}
\end{tikzpicture}%
}
\endgroup
    \caption{Developer responses to the frequency scale item, ``How often is the following statement true about the code your team writes?'' shown as percentages across frequency options ($N=497$).}
    \Description{Stacked horizontal bars show the frequency distributions for eight team-rated code quality dimensions. Often and always are the most common ratings.}
    \label{fig:team-code-quality}
\end{figure}

Developers also reported generally favorable perceptions of their team's code quality (Figure~\ref{fig:team-code-quality}), although ratings were lower than for their own code. Fewer than 5\% of respondents selected ``rarely'' for each team quality dimension except testability (7.8\%).

All eight dimensions of perceived team code quality were positively correlated with team productivity, organizational performance, and organizational happiness (Table~\ref{tab:team-quality-correlations}). Performance exhibited the strongest correlation with team productivity ($\rho=0.42$), followed by reliability ($\rho=0.36$). Testability exhibited the strongest observed correlation with both organizational performance ($\rho=0.36$) and organizational happiness ($\rho=0.29$). Correlations with organizational happiness were generally weaker than those with team productivity or organizational performance.

\begin{table}[t]
    \caption{Spearman rank correlations between team code quality dimensions and perceived team and organizational outcomes ($N=497$).}
    \label{tab:team-quality-correlations}
    \centering
    \small
    \setlength{\tabcolsep}{3pt}
    \begin{tabular}{@{}lccc@{}}
        \toprule
        \shortstack[l]{Code Quality\\Dimension} & \shortstack{Team\\Productivity} & \shortstack{Org.\\Performance} & \shortstack{Org.\\Happiness} \\
        \midrule
        Maintainability & 0.35 & 0.35 & 0.28 \\
        Performance & 0.42 & 0.34 & 0.28 \\
        Readability & 0.28 & 0.26 & 0.26 \\
        Reliability & 0.36 & 0.35 & 0.27 \\
        Reusability & 0.33 & 0.35 & 0.23 \\
        Robustness & 0.35 & 0.32 & 0.24 \\
        Security & 0.33 & 0.32 & 0.20 \\
        Testability & 0.35 & 0.36 & 0.29 \\
        \bottomrule
    \end{tabular}
\end{table}

\subsection{The Self--Team Perception Gap (RQ3)}
\label{sec:rq3}

On average, developers rated their own code more favorably than their team's code across all eight quality dimensions. The largest mean differences were observed for readability (0.57 points on the five-point frequency scale), maintainability (0.44), reusability (0.37), and testability (0.34), while the smallest differences were observed for performance (0.17) and security (0.20). All eight paired comparisons remained statistically significant after Holm correction (Table~\ref{tab:wilcoxon-results}).

\begin{table*}[t]
    \caption{Paired comparisons between individual and team code quality ratings ($N=486$). Mean differences represent self minus team ratings on the five-point frequency scale. All one-sided Wilcoxon signed-rank tests yielded $p<0.001$ and remained significant after Holm correction.}
    \label{tab:wilcoxon-results}
    \centering
    \small
    \begin{tabular}{@{}lrrrrr@{}}
        \toprule
        Dimension & Wilcoxon $W$ & Mean Difference & Self Higher (\%) & Equal (\%) & Team Higher (\%) \\
        \midrule
        Security & 8,238 & 0.20 & 23.7 & 71.0 & 5.3 \\
        Readability & 30,422.5 & 0.57 & 48.6 & 47.9 & 3.5 \\
        Maintainability & 22,461.5 & 0.44 & 40.5 & 54.1 & 5.3 \\
        Robustness & 15,944 & 0.25 & 30.5 & 57.6 & 11.9 \\
        Performance & 9,120 & 0.17 & 22.6 & 67.5 & 9.9 \\
        Reliability & 13,399 & 0.28 & 29.2 & 62.8 & 8.0 \\
        Reusability & 18,112 & 0.37 & 34.8 & 57.6 & 7.6 \\
        Testability & 16,189 & 0.34 & 32.7 & 59.7 & 7.6 \\
        \bottomrule
    \end{tabular}
\end{table*}

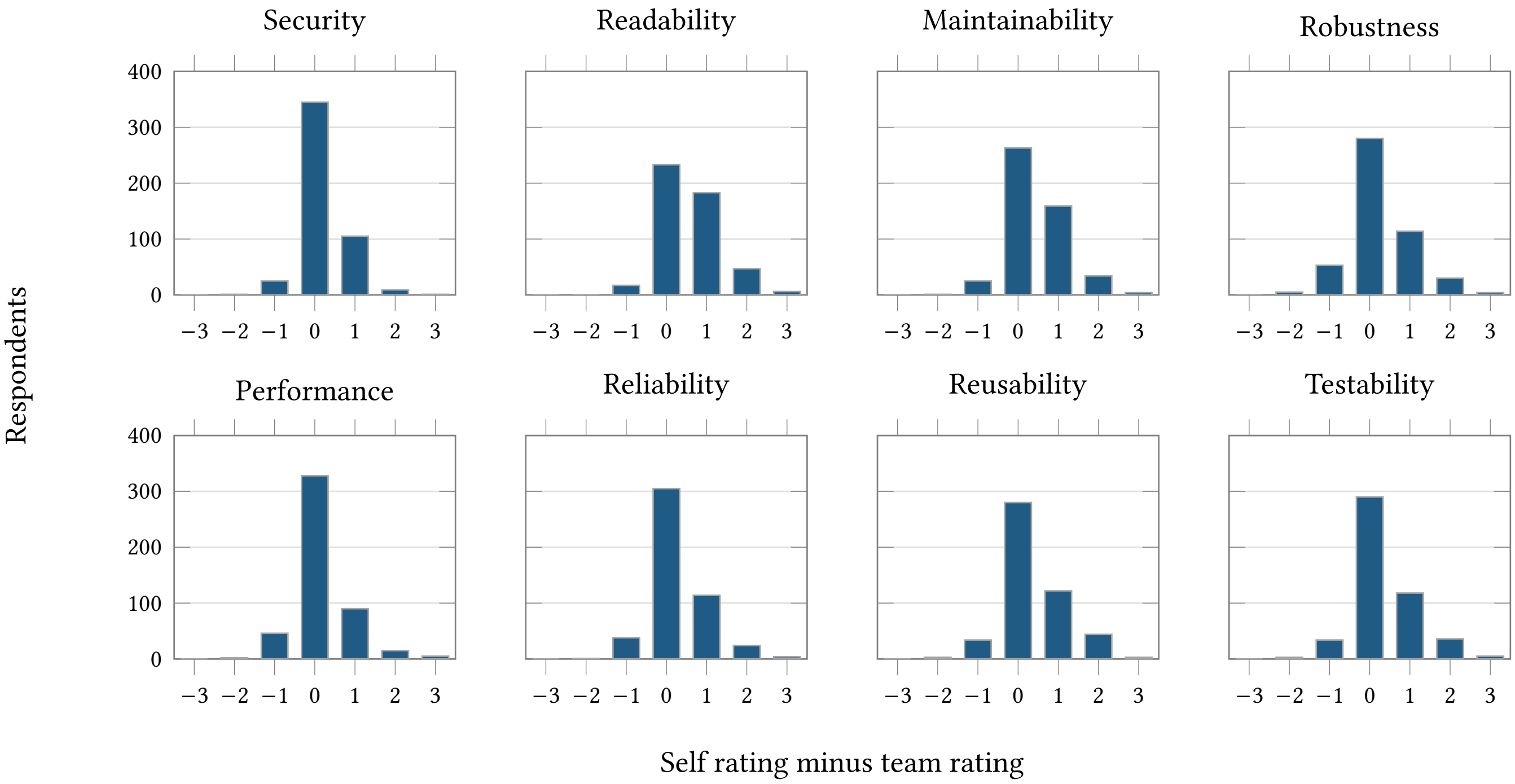
\begin{figure*}[t]
    \centering
    % Full survey; figure analysis N=486.
\begingroup
\definecolor{CQBlue}{HTML}{205B85}
\resizebox{\textwidth}{!}{%
\begin{tikzpicture}
\begin{groupplot}[group style={group size=4 by 2,horizontal sep=.65cm,vertical sep=1.3cm,yticklabels at=edge left},
width=.235\textwidth,height=.205\textwidth,ybar,/tikz/bar width=7pt,xmin=-3.5,xmax=3.5,ymin=0,ymax=400,xtick={-3,-2,-1,0,1,2,3},ytick={0,100,200,300,400},tick label style={font=\scriptsize},title style={font=\small},ymajorgrids,grid style={black!12},axis line style={black!50}]
\nextgroupplot[title={Security}]
\addplot[fill=CQBlue,draw=black!35] coordinates {(-3,0) (-2,1) (-1,25) (0,345) (1,105) (2,9) (3,1)};
\nextgroupplot[title={Readability}]
\addplot[fill=CQBlue,draw=black!35] coordinates {(-3,0) (-2,0) (-1,17) (0,233) (1,183) (2,47) (3,6)};
\nextgroupplot[title={Maintainability}]
\addplot[fill=CQBlue,draw=black!35] coordinates {(-3,0) (-2,1) (-1,25) (0,263) (1,159) (2,34) (3,4)};
\nextgroupplot[title={Robustness}]
\addplot[fill=CQBlue,draw=black!35] coordinates {(-3,0) (-2,5) (-1,53) (0,280) (1,114) (2,30) (3,4)};
\nextgroupplot[title={Performance}]
\addplot[fill=CQBlue,draw=black!35] coordinates {(-3,0) (-2,2) (-1,46) (0,328) (1,90) (2,15) (3,5)};
\nextgroupplot[title={Reliability}]
\addplot[fill=CQBlue,draw=black!35] coordinates {(-3,0) (-2,1) (-1,38) (0,305) (1,114) (2,24) (3,4)};
\nextgroupplot[title={Reusability}]
\addplot[fill=CQBlue,draw=black!35] coordinates {(-3,0) (-2,3) (-1,34) (0,280) (1,122) (2,44) (3,3)};
\nextgroupplot[title={Testability}]
\addplot[fill=CQBlue,draw=black!35] coordinates {(-3,0) (-2,3) (-1,34) (0,290) (1,118) (2,36) (3,5)};
\end{groupplot}
\node[font=\small,rotate=90,anchor=south] at ([xshift=-34pt]$(group c1r1.north west)!.5!(group c1r2.south west)$) {Respondents};
\node[font=\small,anchor=north] at ([yshift=-21pt]$(group c1r2.south west)!.5!(group c4r2.south east)$) {Self rating minus team rating};
\end{tikzpicture}%
}
\endgroup
    \caption{Distribution of differences in self- versus team-rated code quality responses by dimension ($N=486$). Positive values indicate higher self-ratings.}
    \Description{Eight histograms of paired differences. Positive differences are more common than negative differences across every dimension.}
    \label{fig:self-team-quality-differences}
\end{figure*}

Figure~\ref{fig:self-team-quality-differences} illustrates the distribution of paired differences across the eight quality dimensions. Although many developers rated their own and their team's code equally, differences consistently favored self-ratings. For readability, 48.6\% of respondents rated their own code more favorably, compared with only 3.5\% who rated their team's code more favorably.

\subsection{Factor Analysis and Productivity Outcomes}
\label{sec:factor-analysis-results}

\begin{figure}[t]
    \centering
    % Full survey; figure analysis N=486.
\begingroup
\definecolor{CQBlue}{HTML}{205B85}
\resizebox{\columnwidth}{!}{%
\begin{tikzpicture}
\begin{axis}[
width=\columnwidth,height=.7\columnwidth,xmin=.5,xmax=16.5,ymin=0,ymax=8,xtick={1,2,4,6,8,10,12,14,16},ytick={0,2,4,6,8},xlabel={Factor number},ylabel={Eigenvalue},ymajorgrids,tick label style={font=\scriptsize},label style={font=\scriptsize}, axis line style={black!50},grid style={black!12},tick align=outside
]
\addplot[CQBlue,thick,mark=*,mark size=1.8pt] coordinates {(1,7.4687318) (2,1.8625602) (3,0.93964935) (4,0.85702919) (5,0.75216943) (6,0.65783726) (7,0.55718873) (8,0.47104798) (9,0.41242756) (10,0.38919637) (11,0.34843179) (12,0.29803186) (13,0.27790501) (14,0.26542182) (15,0.23754684) (16,0.2048248)};
\addplot[black!60,dashed] coordinates {(0.5,1) (16.5,1)};
\end{axis}
\end{tikzpicture}%
}
\endgroup
    \caption{Scree plot of eigenvalues for the 16 code quality items ($N=486$). The dashed line indicates an eigenvalue of one.}
    \Description{The first two eigenvalues exceed one, at approximately 7.47 and 1.86. All subsequent eigenvalues are below one.}
    \label{fig:scree-plot}
\end{figure}
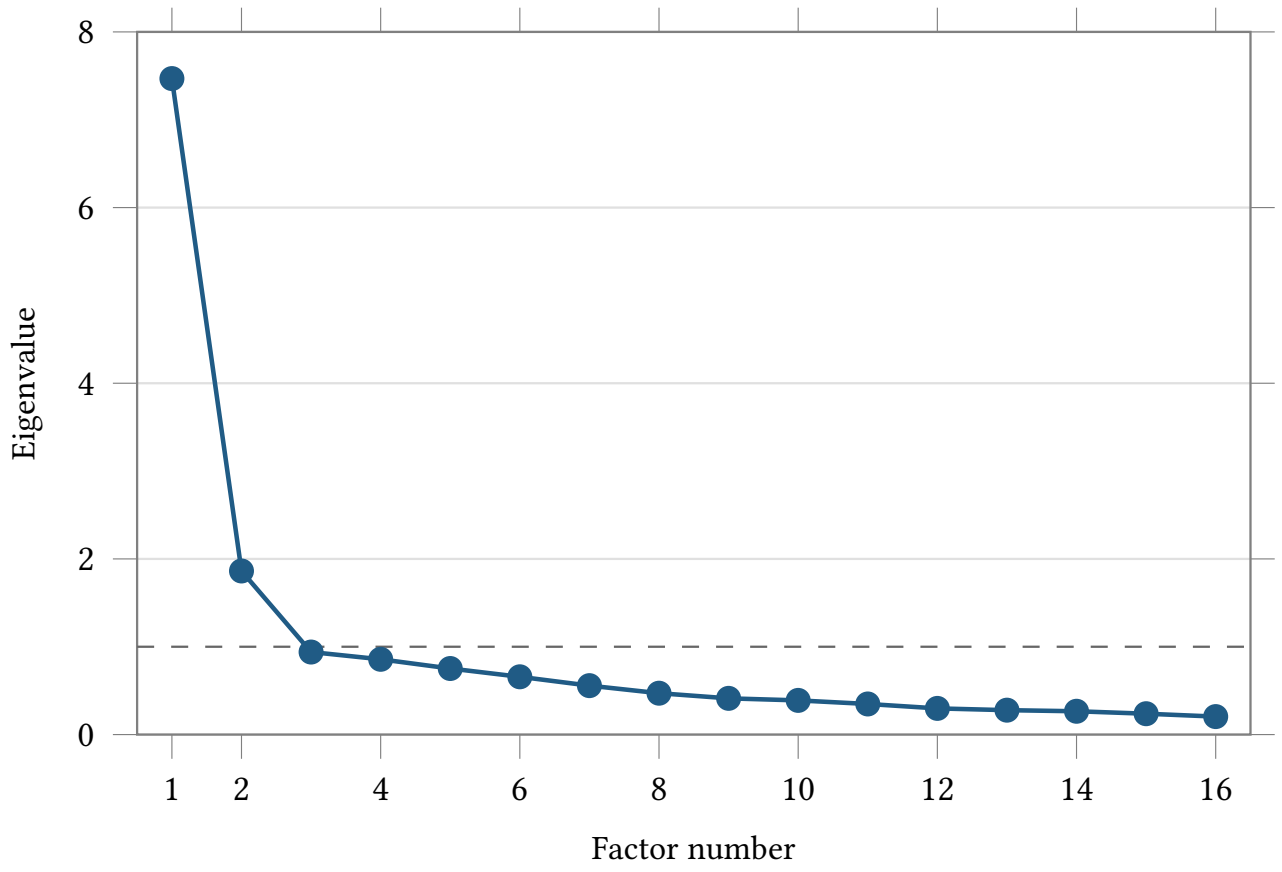

The Kaiser--Meyer--Olkin measure of sampling adequacy (0.914) and Bartlett's test of sphericity ($p<0.001$) supported the suitability of the 16 code quality items for exploratory factor analysis. Two factors were retained, with eigenvalues of approximately 7.47 and 1.86; all remaining eigenvalues were below one (Figure~\ref{fig:scree-plot}).

The rotated factor loadings revealed two interpretable factors: Team Code Quality and Self Code Quality, each loading predominantly on items corresponding to its respective perspective (Figure~\ref{fig:factor-loadings}).

\begin{figure*}[t]
    \centering
    % Full survey; figure analysis N=486.
\begingroup
\definecolor{CQBlue}{HTML}{205B85}
\resizebox{\textwidth}{!}{%
\begin{tikzpicture}
\begin{scope}[x=.85cm,y=.62cm]
\node[font=\bfseries\small,anchor=south] at (4,2.1) {Team-rated items};
\node[font=\bfseries\small,anchor=south] at (12,2.1) {Self-rated items};
\node[anchor=east,font=\small] at (-.16,1.5) {Team factor};
\node[anchor=east,font=\small] at (-.16,.5) {Self factor};
\fill[CQBlue!74!white] (0,1) rectangle (1,2);
\draw[white,line width=.4pt] (0,1) rectangle (1,2);
\node[font=\small,text=white] at (0.5,1.5) {0.744};
\fill[CQBlue!30!white] (0,0) rectangle (1,1);
\draw[white,line width=.4pt] (0,0) rectangle (1,1);
\node[font=\small,text=black] at (0.5,0.5) {0.297};
\node[font=\small,rotate=55,anchor=east] at (0.5,-.15) {Maintainability};
\fill[CQBlue!72!white] (1,1) rectangle (2,2);
\draw[white,line width=.4pt] (1,1) rectangle (2,2);
\node[font=\small,text=white] at (1.5,1.5) {0.723};
\fill[CQBlue!27!white] (1,0) rectangle (2,1);
\draw[white,line width=.4pt] (1,0) rectangle (2,1);
\node[font=\small,text=black] at (1.5,0.5) {0.267};
\node[font=\small,rotate=55,anchor=east] at (1.5,-.15) {Performance};
\fill[CQBlue!67!white] (2,1) rectangle (3,2);
\draw[white,line width=.4pt] (2,1) rectangle (3,2);
\node[font=\small,text=white] at (2.5,1.5) {0.670};
\fill[CQBlue!29!white] (2,0) rectangle (3,1);
\draw[white,line width=.4pt] (2,0) rectangle (3,1);
\node[font=\small,text=black] at (2.5,0.5) {0.290};
\node[font=\small,rotate=55,anchor=east] at (2.5,-.15) {Readability};
\fill[CQBlue!76!white] (3,1) rectangle (4,2);
\draw[white,line width=.4pt] (3,1) rectangle (4,2);
\node[font=\small,text=white] at (3.5,1.5) {0.756};
\fill[CQBlue!28!white] (3,0) rectangle (4,1);
\draw[white,line width=.4pt] (3,0) rectangle (4,1);
\node[font=\small,text=black] at (3.5,0.5) {0.277};
\node[font=\small,rotate=55,anchor=east] at (3.5,-.15) {Reliability};
\fill[CQBlue!76!white] (4,1) rectangle (5,2);
\draw[white,line width=.4pt] (4,1) rectangle (5,2);
\node[font=\small,text=white] at (4.5,1.5) {0.760};
\fill[CQBlue!20!white] (4,0) rectangle (5,1);
\draw[white,line width=.4pt] (4,0) rectangle (5,1);
\node[font=\small,text=black] at (4.5,0.5) {0.199};
\node[font=\small,rotate=55,anchor=east] at (4.5,-.15) {Reusability};
\fill[CQBlue!76!white] (5,1) rectangle (6,2);
\draw[white,line width=.4pt] (5,1) rectangle (6,2);
\node[font=\small,text=white] at (5.5,1.5) {0.763};
\fill[CQBlue!24!white] (5,0) rectangle (6,1);
\draw[white,line width=.4pt] (5,0) rectangle (6,1);
\node[font=\small,text=black] at (5.5,0.5) {0.236};
\node[font=\small,rotate=55,anchor=east] at (5.5,-.15) {Robustness};
\fill[CQBlue!52!white] (6,1) rectangle (7,2);
\draw[white,line width=.4pt] (6,1) rectangle (7,2);
\node[font=\small,text=black] at (6.5,1.5) {0.524};
\fill[CQBlue!41!white] (6,0) rectangle (7,1);
\draw[white,line width=.4pt] (6,0) rectangle (7,1);
\node[font=\small,text=black] at (6.5,0.5) {0.414};
\node[font=\small,rotate=55,anchor=east] at (6.5,-.15) {Security};
\fill[CQBlue!71!white] (7,1) rectangle (8,2);
\draw[white,line width=.4pt] (7,1) rectangle (8,2);
\node[font=\small,text=white] at (7.5,1.5) {0.710};
\fill[CQBlue!28!white] (7,0) rectangle (8,1);
\draw[white,line width=.4pt] (7,0) rectangle (8,1);
\node[font=\small,text=black] at (7.5,0.5) {0.276};
\node[font=\small,rotate=55,anchor=east] at (7.5,-.15) {Testability};
\fill[CQBlue!20!white] (8,1) rectangle (9,2);
\draw[white,line width=.4pt] (8,1) rectangle (9,2);
\node[font=\small,text=black] at (8.5,1.5) {0.200};
\fill[CQBlue!71!white] (8,0) rectangle (9,1);
\draw[white,line width=.4pt] (8,0) rectangle (9,1);
\node[font=\small,text=white] at (8.5,0.5) {0.712};
\node[font=\small,rotate=55,anchor=east] at (8.5,-.15) {Maintainability};
\fill[CQBlue!36!white] (9,1) rectangle (10,2);
\draw[white,line width=.4pt] (9,1) rectangle (10,2);
\node[font=\small,text=black] at (9.5,1.5) {0.361};
\fill[CQBlue!63!white] (9,0) rectangle (10,1);
\draw[white,line width=.4pt] (9,0) rectangle (10,1);
\node[font=\small,text=white] at (9.5,0.5) {0.635};
\node[font=\small,rotate=55,anchor=east] at (9.5,-.15) {Performance};
\fill[CQBlue!19!white] (10,1) rectangle (11,2);
\draw[white,line width=.4pt] (10,1) rectangle (11,2);
\node[font=\small,text=black] at (10.5,1.5) {0.188};
\fill[CQBlue!56!white] (10,0) rectangle (11,1);
\draw[white,line width=.4pt] (10,0) rectangle (11,1);
\node[font=\small,text=black] at (10.5,0.5) {0.559};
\node[font=\small,rotate=55,anchor=east] at (10.5,-.15) {Readability};
\fill[CQBlue!21!white] (11,1) rectangle (12,2);
\draw[white,line width=.4pt] (11,1) rectangle (12,2);
\node[font=\small,text=black] at (11.5,1.5) {0.214};
\fill[CQBlue!73!white] (11,0) rectangle (12,1);
\draw[white,line width=.4pt] (11,0) rectangle (12,1);
\node[font=\small,text=white] at (11.5,0.5) {0.735};
\node[font=\small,rotate=55,anchor=east] at (11.5,-.15) {Reliability};
\fill[CQBlue!31!white] (12,1) rectangle (13,2);
\draw[white,line width=.4pt] (12,1) rectangle (13,2);
\node[font=\small,text=black] at (12.5,1.5) {0.306};
\fill[CQBlue!51!white] (12,0) rectangle (13,1);
\draw[white,line width=.4pt] (12,0) rectangle (13,1);
\node[font=\small,text=black] at (12.5,0.5) {0.510};
\node[font=\small,rotate=55,anchor=east] at (12.5,-.15) {Reusability};
\fill[CQBlue!20!white] (13,1) rectangle (14,2);
\draw[white,line width=.4pt] (13,1) rectangle (14,2);
\node[font=\small,text=black] at (13.5,1.5) {0.195};
\fill[CQBlue!73!white] (13,0) rectangle (14,1);
\draw[white,line width=.4pt] (13,0) rectangle (14,1);
\node[font=\small,text=white] at (13.5,0.5) {0.728};
\node[font=\small,rotate=55,anchor=east] at (13.5,-.15) {Robustness};
\fill[CQBlue!21!white] (14,1) rectangle (15,2);
\draw[white,line width=.4pt] (14,1) rectangle (15,2);
\node[font=\small,text=black] at (14.5,1.5) {0.208};
\fill[CQBlue!65!white] (14,0) rectangle (15,1);
\draw[white,line width=.4pt] (14,0) rectangle (15,1);
\node[font=\small,text=white] at (14.5,0.5) {0.653};
\node[font=\small,rotate=55,anchor=east] at (14.5,-.15) {Security};
\fill[CQBlue!31!white] (15,1) rectangle (16,2);
\draw[white,line width=.4pt] (15,1) rectangle (16,2);
\node[font=\small,text=black] at (15.5,1.5) {0.313};
\fill[CQBlue!47!white] (15,0) rectangle (16,1);
\draw[white,line width=.4pt] (15,0) rectangle (16,1);
\node[font=\small,text=black] at (15.5,0.5) {0.474};
\node[font=\small,rotate=55,anchor=east] at (15.5,-.15) {Testability};
\draw[black!55] (8,0)--(8,2);\end{scope}
\end{tikzpicture}%
}
\endgroup
    \caption{Varimax-rotated factor loadings for Team Code Quality and Self Code Quality ($N=486$).}
    \Description{A two-row heatmap showing that the team factor loads more heavily on team-related items, and the self factor loads more heavily on self-related items.}
    \label{fig:factor-loadings}
\end{figure*}

\subsubsection{Self Code Quality}

In a single-predictor ordinal logistic regression model, the Self Code Quality factor was positively associated with perceived individual productivity ($\beta=0.59$). A one-unit increase in the factor score was associated with 1.81 times the odds of reporting a higher level of individual productivity.

\subsubsection{Team Code Quality}

The Team Code Quality factor was significantly associated with all four outcomes in single-predictor models. A one-unit increase in the factor score was associated with 2.83 times the odds of reporting higher team productivity, 2.44 times the odds of higher organizational performance, 1.99 times the odds of higher organizational happiness, and 1.87 times the odds of higher individual productivity.

\subsubsection{Combined Code Quality Factors}

When both quality factors were included in the regression models, Team Code Quality remained significantly associated with all four outcomes after Holm correction (Table~\ref{tab:combined-quality-regression}). Self Code Quality remained significantly associated with individual productivity ($\beta=0.52$, $p<0.001$), accounting for Team Code Quality. Its association with organizational performance ($\beta=0.20$, unadjusted $p=0.032$) did not remain statistically significant after correction ($p=0.096$). No other associations involving Self Code Quality remained statistically significant after correction.

\begin{table*}[t]
    \caption{Combined-factor ordinal logistic regression results for perceived individual, team, and organizational outcomes ($N=486$). Odds ratios represent a one-unit increase in the corresponding factor score, accounting for the other factor. Confidence intervals are unadjusted 95\% intervals. Bold odds ratios indicate statistical significance after Holm correction across the eight predictor tests.}
    \label{tab:combined-quality-regression}
    \centering
    \small
    \begin{tabular}{@{}lcccc@{}}
        \toprule
        & \multicolumn{2}{c}{Self Code Quality} & \multicolumn{2}{c}{Team Code Quality} \\
        \cmidrule(lr){2-3}
        \cmidrule(lr){4-5}
        Outcome & Odds Ratio (95\% CI) & Adjusted $p$ & Odds Ratio (95\% CI) & Adjusted $p$ \\
        \midrule
        Individual productivity & \textbf{1.69} (1.37--2.08) & $<0.001$ & \textbf{1.76} (1.43--2.17) & $<0.001$ \\
        Team productivity & 1.18 (0.98--1.44) & 0.102 & \textbf{2.80} (2.27--3.45) & $<0.001$ \\
        Organizational performance & 1.22 (1.02--1.47) & 0.096 & \textbf{2.41} (1.99--2.92) & $<0.001$ \\
        Organizational happiness & 1.21 (1.00--1.46) & 0.102 & \textbf{1.95} (1.61--2.36) & $<0.001$ \\
        \bottomrule
    \end{tabular}
\end{table*}

\subsection{AI Usage and Perceived Individual Code Quality (RQ4)}
\label{sec:rq4}

\begin{figure}[t]
    \centering
    % Full survey; figure analysis N=486.
\begingroup
\definecolor{CQBlue}{HTML}{205B85}
\resizebox{\columnwidth}{!}{%
\begin{tikzpicture}
\begin{axis}[
width=\columnwidth,height=0.85\columnwidth,xmin=-0.8,xmax=0.6,ymin=.5,ymax=8.5,y dir=reverse,ytick={1,2,3,4,5,6,7,8},yticklabels={{Security},{Readability},{Maintainability},{Robustness},{Performance},{Reliability},{Reusability},{Testability}},xtick={-0.75,-0.5,-0.25,0,0.25,0.5},xlabel={Coefficient (log-odds)},xmajorgrids,tick label style={font=\scriptsize},label style={font=\scriptsize}, axis line style={black!50},grid style={black!12},tick align=outside
]
\addplot[black!60,dashed,forget plot] coordinates {(0,0.5) (0,8.5)};
\addplot[CQBlue,thick,no marks] coordinates {(-0.55569464,1) (0.24801935,1)};
\addplot[CQBlue,thick,no marks] coordinates {(-0.55569464,0.925) (-0.55569464,1.075)};
\addplot[CQBlue,thick,no marks] coordinates {(0.24801935,0.925) (0.24801935,1.075)};
\addplot[CQBlue,only marks,mark=*,mark size=2pt] coordinates {(-0.15383765,1)};
\addplot[CQBlue,thick,no marks] coordinates {(-0.67855454,2) (0.1298998,2)};
\addplot[CQBlue,thick,no marks] coordinates {(-0.67855454,1.925) (-0.67855454,2.075)};
\addplot[CQBlue,thick,no marks] coordinates {(0.1298998,1.925) (0.1298998,2.075)};
\addplot[CQBlue,only marks,mark=*,mark size=2pt] coordinates {(-0.27432737,2)};
\addplot[CQBlue,thick,no marks] coordinates {(-0.4981651,3) (0.29092239,3)};
\addplot[CQBlue,thick,no marks] coordinates {(-0.4981651,2.925) (-0.4981651,3.075)};
\addplot[CQBlue,thick,no marks] coordinates {(0.29092239,2.925) (0.29092239,3.075)};
\addplot[CQBlue,only marks,mark=*,mark size=2pt] coordinates {(-0.10362136,3)};
\addplot[CQBlue,thick,no marks] coordinates {(-0.41052634,4) (0.36451386,4)};
\addplot[CQBlue,thick,no marks] coordinates {(-0.41052634,3.925) (-0.41052634,4.075)};
\addplot[CQBlue,thick,no marks] coordinates {(0.36451386,3.925) (0.36451386,4.075)};
\addplot[CQBlue,only marks,mark=*,mark size=2pt] coordinates {(-0.023006237,4)};
\addplot[CQBlue,thick,no marks] coordinates {(-0.63456513,5) (0.15598556,5)};
\addplot[CQBlue,thick,no marks] coordinates {(-0.63456513,4.925) (-0.63456513,5.075)};
\addplot[CQBlue,thick,no marks] coordinates {(0.15598556,4.925) (0.15598556,5.075)};
\addplot[CQBlue,only marks,mark=*,mark size=2pt] coordinates {(-0.23928978,5)};
\addplot[CQBlue,thick,no marks] coordinates {(-0.61738005,6) (0.19569835,6)};
\addplot[CQBlue,thick,no marks] coordinates {(-0.61738005,5.925) (-0.61738005,6.075)};
\addplot[CQBlue,thick,no marks] coordinates {(0.19569835,5.925) (0.19569835,6.075)};
\addplot[CQBlue,only marks,mark=*,mark size=2pt] coordinates {(-0.21084085,6)};
\addplot[CQBlue,thick,no marks] coordinates {(-0.25989471,7) (0.51756018,7)};
\addplot[CQBlue,thick,no marks] coordinates {(-0.25989471,6.925) (-0.25989471,7.075)};
\addplot[CQBlue,thick,no marks] coordinates {(0.51756018,6.925) (0.51756018,7.075)};
\addplot[CQBlue,only marks,mark=*,mark size=2pt] coordinates {(0.12883274,7)};
\addplot[CQBlue,thick,no marks] coordinates {(-0.33872923,8) (0.43072363,8)};
\addplot[CQBlue,thick,no marks] coordinates {(-0.33872923,7.925) (-0.33872923,8.075)};
\addplot[CQBlue,thick,no marks] coordinates {(0.43072363,7.925) (0.43072363,8.075)};
\addplot[CQBlue,only marks,mark=*,mark size=2pt] coordinates {(0.045997201,8)};
\end{axis}
\end{tikzpicture}%
}
\endgroup
    \caption{Ordinal logistic regression coefficients relating regular AI usage to each self-rated code quality dimension, with 95\% confidence intervals ($N=486$).}
    \Description{Six of the eight coefficients are negative and two are positive. All eight confidence intervals cross zero.}
    \label{fig:individual-ai-effects}
\end{figure}
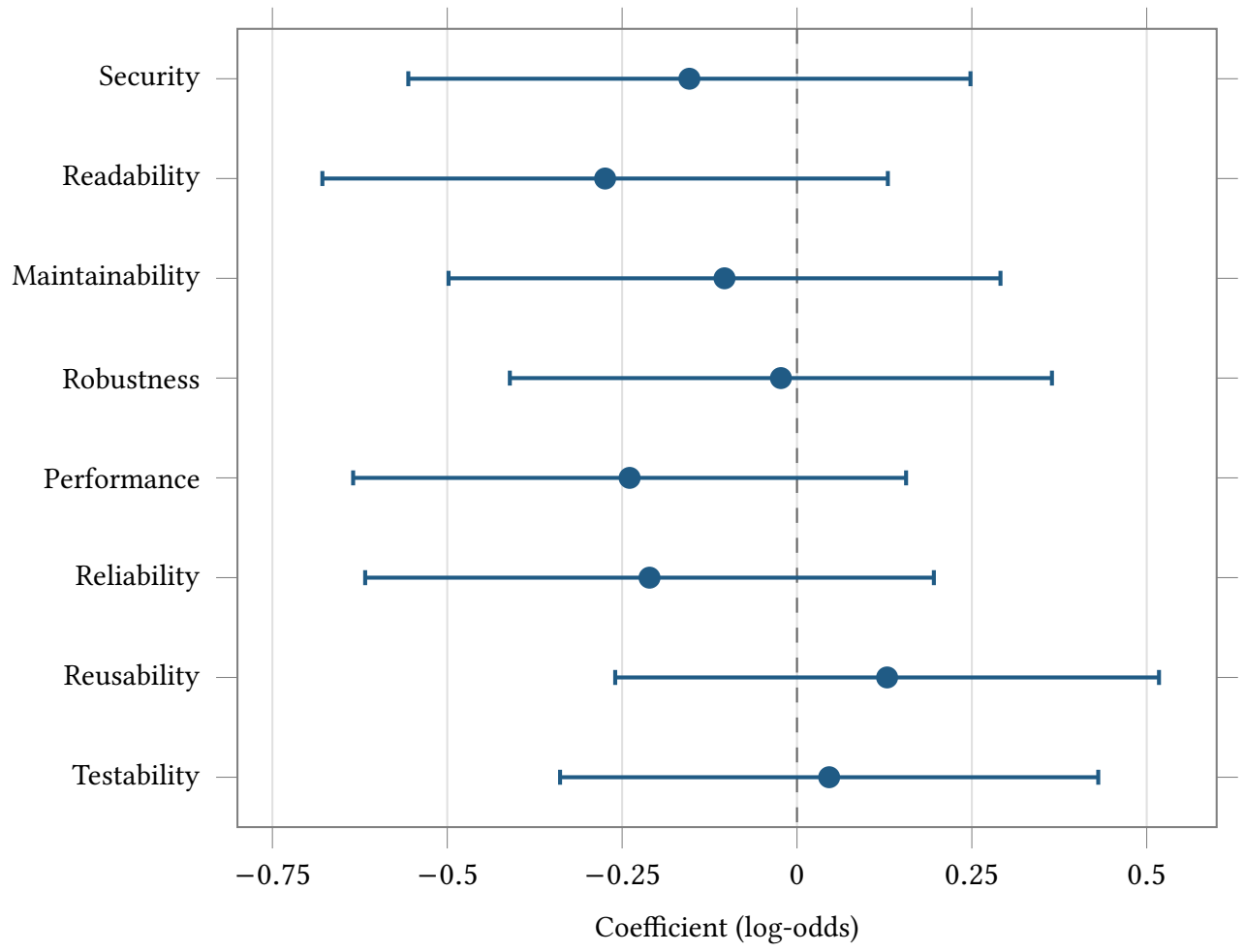

Ordinal logistic regression models comparing regular and nonregular AI users revealed negative coefficients for six of the eight self-perceived code quality dimensions, with reusability and testability exhibiting positive coefficients. None of these associations were statistically significant (Figure~\ref{fig:individual-ai-effects}).

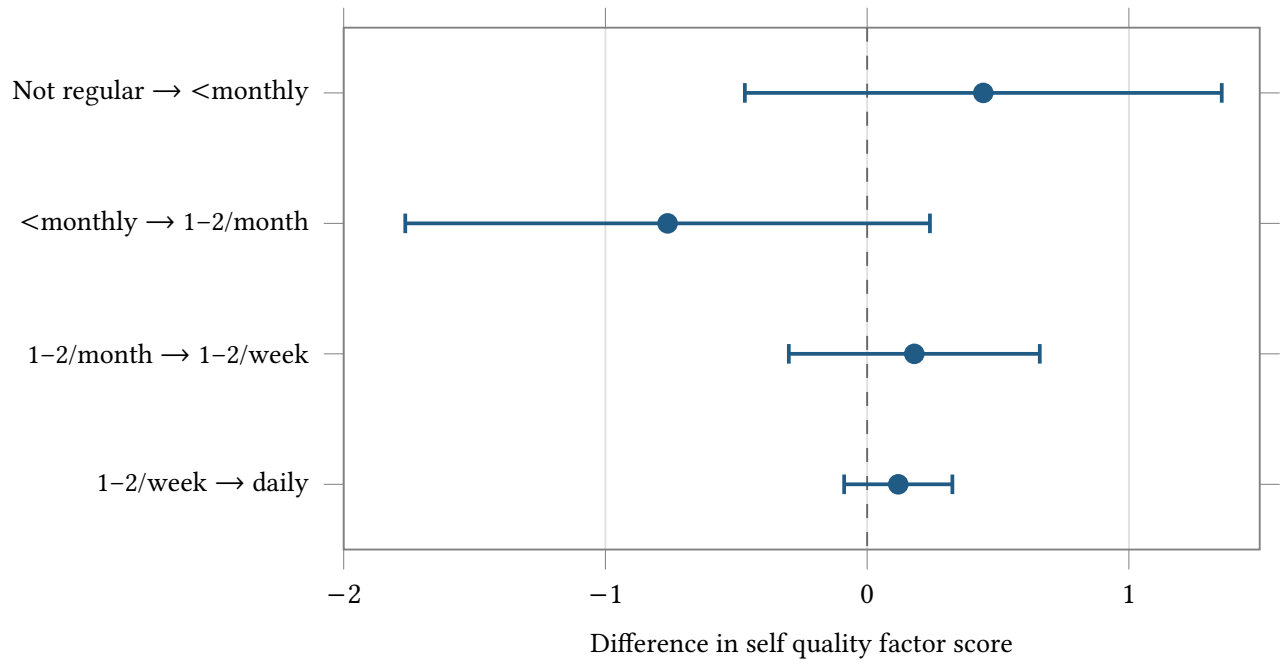
\begin{figure}[t]
    \centering
    % Full survey; figure analysis N=486.
\begingroup
\definecolor{CQBlue}{HTML}{205B85}
\resizebox{\columnwidth}{!}{%
\begin{tikzpicture}
\begin{axis}[
width=\columnwidth,height=0.65\columnwidth,xmin=-2,xmax=1.5,ymin=.5,ymax=4.5,y dir=reverse,ytick={1,2,3,4},yticklabels={{Not regular $\rightarrow$ $<$monthly},{$<$monthly $\rightarrow$ 1--2/month},{1--2/month $\rightarrow$ 1--2/week},{1--2/week $\rightarrow$ daily}},xtick={-2,-1,0,1},xlabel={Difference in self quality factor score},xmajorgrids,tick label style={font=\scriptsize},label style={font=\scriptsize}, axis line style={black!50},grid style={black!12},tick align=outside
]
\addplot[black!60,dashed,forget plot] coordinates {(0,0.5) (0,4.5)};
\addplot[CQBlue,thick,no marks] coordinates {(-0.46725278,1) (1.354882,1)};
\addplot[CQBlue,thick,no marks] coordinates {(-0.46725278,0.925) (-0.46725278,1.075)};
\addplot[CQBlue,thick,no marks] coordinates {(1.354882,0.925) (1.354882,1.075)};
\addplot[CQBlue,only marks,mark=*,mark size=2pt] coordinates {(0.44381463,1)};
\addplot[CQBlue,thick,no marks] coordinates {(-1.7647471,2) (0.23986412,2)};
\addplot[CQBlue,thick,no marks] coordinates {(-1.7647471,1.925) (-1.7647471,2.075)};
\addplot[CQBlue,thick,no marks] coordinates {(0.23986412,1.925) (0.23986412,2.075)};
\addplot[CQBlue,only marks,mark=*,mark size=2pt] coordinates {(-0.76244149,2)};
\addplot[CQBlue,thick,no marks] coordinates {(-0.29932386,3) (0.65960309,3)};
\addplot[CQBlue,thick,no marks] coordinates {(-0.29932386,2.925) (-0.29932386,3.075)};
\addplot[CQBlue,thick,no marks] coordinates {(0.65960309,2.925) (0.65960309,3.075)};
\addplot[CQBlue,only marks,mark=*,mark size=2pt] coordinates {(0.18013962,3)};
\addplot[CQBlue,thick,no marks] coordinates {(-0.087911238,4) (0.32565485,4)};
\addplot[CQBlue,thick,no marks] coordinates {(-0.087911238,3.925) (-0.087911238,4.075)};
\addplot[CQBlue,thick,no marks] coordinates {(0.32565485,3.925) (0.32565485,4.075)};
\addplot[CQBlue,only marks,mark=*,mark size=2pt] coordinates {(0.1188718,4)};
\end{axis}
\end{tikzpicture}%
}
\endgroup
    \caption{Stairstep contrast coefficients from a linear regression of self code quality factor scores on individual AI usage frequency, with 95\% confidence intervals ($N=486$). Not regular denotes respondents who did not report regular AI usage.}
    \Description{Four coefficients for adjacent frequency contrasts; all confidence intervals cross zero. The less-than-monthly to once-or-twice-monthly contrast is negative.}
    \label{fig:individual-ai-frequency}
\end{figure}

Sequential contrasts examining AI usage frequency revealed no statistically significant differences in Self Code Quality factor scores between adjacent frequency categories (Figure~\ref{fig:individual-ai-frequency}). The contrast between ``Less than once a month'' and ``Once or twice a month'' was negative, while the remaining three contrasts were positive. Notably, only four respondents reported using AI less than once a month, limiting the precision of estimates involving this group.

\subsection{Team AI Adoption and Perceived Code Quality (RQ5)}
\label{sec:rq5}

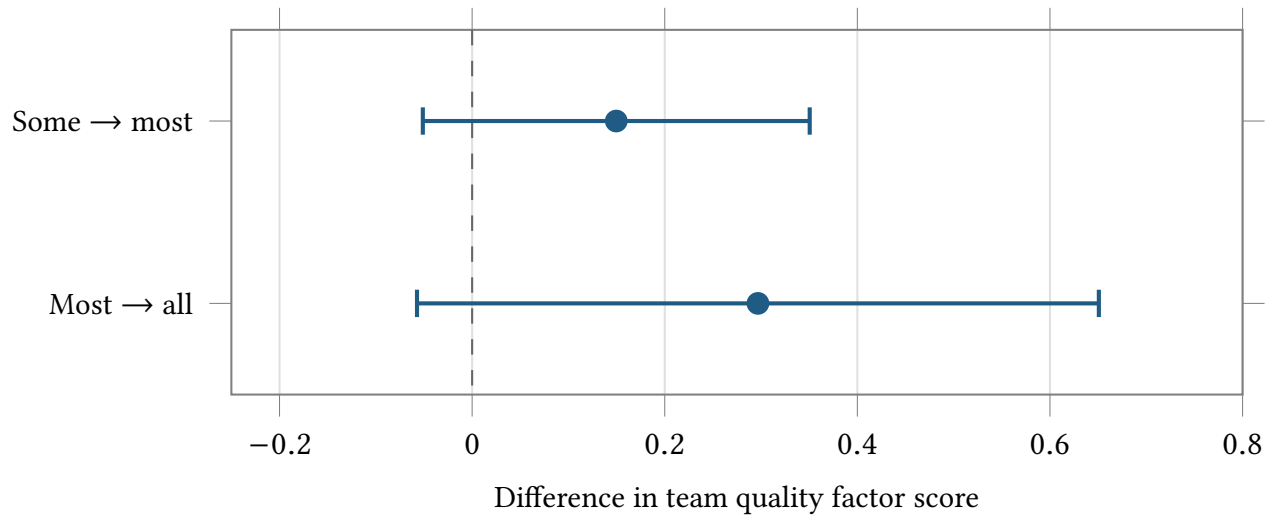
\begin{figure}[t]
    \centering
    % Full survey; figure analysis N=363.
\begingroup
\definecolor{CQBlue}{HTML}{205B85}
\resizebox{\columnwidth}{!}{%
\begin{tikzpicture}
\begin{axis}[
width=\columnwidth,height=0.48\columnwidth,xmin=-0.25,xmax=0.8,ymin=.5,ymax=2.5,y dir=reverse,ytick={1,2},yticklabels={{Some $\rightarrow$ most},{Most $\rightarrow$ all}},xtick={-0.2,0,0.2,0.4,0.6,0.8},xlabel={Difference in team quality factor score},xmajorgrids,tick label style={font=\scriptsize},label style={font=\scriptsize}, axis line style={black!50},grid style={black!12},tick align=outside
]
\addplot[black!60,dashed,forget plot] coordinates {(0,0.5) (0,2.5)};
\addplot[CQBlue,thick,no marks] coordinates {(-0.051197366,1) (0.35051992,1)};
\addplot[CQBlue,thick,no marks] coordinates {(-0.051197366,0.925) (-0.051197366,1.075)};
\addplot[CQBlue,thick,no marks] coordinates {(0.35051992,0.925) (0.35051992,1.075)};
\addplot[CQBlue,only marks,mark=*,mark size=2pt] coordinates {(0.14966128,1)};
\addplot[CQBlue,thick,no marks] coordinates {(-0.057239682,2) (0.65075417,2)};
\addplot[CQBlue,thick,no marks] coordinates {(-0.057239682,1.925) (-0.057239682,2.075)};
\addplot[CQBlue,thick,no marks] coordinates {(0.65075417,1.925) (0.65075417,2.075)};
\addplot[CQBlue,only marks,mark=*,mark size=2pt] coordinates {(0.29675724,2)};
\end{axis}
\end{tikzpicture}%
}
\endgroup
    \caption{Stairstep contrast coefficients from a linear regression of team code quality factor scores on team AI adoption, with 95\% confidence intervals ($N=363$).}
    \Description{Both team adoption contrasts have positive point estimates but confidence intervals crossing zero.}
    \label{fig:team-ai-usage}
\end{figure}

Sequential contrasts revealed directionally positive associations between greater team AI adoption and the Team Code Quality factor (Figure~\ref{fig:team-ai-usage}). However, neither the contrast from some to most teammates using AI ($\beta=0.150$, $p=0.144$) nor from most to all ($\beta=0.297$, $p=0.100$) was statistically significant.

Because the team adoption question was presented only to regular AI users, these findings reflect the perceptions of developers who regularly use AI.
\section{Discussion}

\subsection{Code Quality Is Multidimensional}

Our findings reinforce the view that code quality is best understood as a collection of interrelated properties rather than as a set of independent characteristics. Reliability, robustness, testability, maintainability, and reusability can reinforce or constrain one another within a shared codebase. For example, code that is reliable but difficult to test or extend may support short-term productivity while undermining long-term team effectiveness.

Our exploratory factor analysis identified two coherent latent factors corresponding to individual and team code quality, suggesting that whose code is being evaluated is an important component of how developers perceive quality. While composite measures may be useful for summarizing overall perceptions, examining their constituent dimensions reveals relationships with engineering outcomes that aggregation may obscure.

\subsection{Code Quality and Productivity Across Levels of Analysis}

Different dimensions of perceived code quality exhibited different relationships with productivity and organizational outcomes. At the individual level, reliability, reusability, and robustness had the strongest observed correlations with productivity. At the team level, performance, reliability, testability, and maintainability were among the most strongly associated dimensions.

Testability provides a particularly interesting illustration. Self-perceived testability exhibited the weakest correlation with individual productivity ($\rho=0.13$), whereas team-perceived testability was more strongly correlated with team productivity ($\rho=0.35$), organizational performance ($\rho=0.36$), and organizational happiness ($\rho=0.29$). This suggests that developers may not directly experience the full value of making their own code easier to test, while benefiting from the testability of code they inherit, integrate with, or maintain.

Further reinforcing the importance of collective quality, our regression analyses found that perceived team code quality remained significantly associated with all four outcome variables when accounting for self-perceived code quality, whereas self-perceived code quality remained significantly associated only with individual productivity after correcting for multiple comparisons.

Consistent with the principles of SPACE \cite{forsgren2021space}, these findings suggest that meaningful measurement must account for both the dimensions being measured and the levels at which benefits are realized. They motivate a portfolio of quality measures rather than a universal ranking of quality attributes, as properties such as security may be essential regardless of their relationship with perceived productivity.

\subsection{The Self--Team Perception Gap}

Developers rated their own code more favorably than their team's on average across all eight quality dimensions, with the largest gaps observed for readability, maintainability, reusability, and testability. Although many respondents rated their own and their team's code equally, those who perceived a difference were more likely to favor their own contributions across every dimension.

While this pattern is consistent with self-enhancement biases documented in psychology \cite{alicke1985selfevaluation}, it may also reflect challenges inherent in collaborative development. Developers possess contextual knowledge about the code they author that others must reconstruct, and many quality attributes depend on how individual contributions interact within a shared codebase.

Descriptively, the self--team gap was particularly pronounced for comprehension-dependent dimensions such as readability and maintainability, and more modest for security and performance. One possible explanation is that the latter dimensions may be more readily evaluated against shared standards, automated checks, or observable system behavior, whereas assessments of readability and maintainability may depend more heavily on an individual's familiarity with the code.

Notably, although ``the code your team writes'' formally includes a respondent's own contributions (\emph{my code} vs.\ \emph{our code}), the clean two-factor split and systematic self-favoring gap raise the possibility that developers mentally treat team code primarily as code authored by others (\emph{my code} vs.\ \emph{others' code}). In practice, developers may draw a sharper distinction between code they personally authored and code they inherit or review from teammates than between individual and collective ownership.

This distinction becomes increasingly relevant as AI agents contribute more code. Developers are increasingly responsible for evaluating and maintaining software they did not personally author, potentially elevating the importance of attributes that facilitate shared understanding. Future research should investigate whether similar perception gaps emerge when developers evaluate AI-authored contributions.

\subsection{The Relationship Between Code Quality and AI Usage Is Unclear and Evolving}

Although no statistically significant associations between AI usage and perceived code quality were observed, the estimated differences favored nonregular AI users across six of the eight individual quality dimensions. Conversely, greater team AI adoption was associated with directionally positive, but similarly non-significant, differences in perceived team code quality. These patterns may reflect differences in how AI is used, selection effects, or changes in developers' awareness of quality issues.

Our data were collected in August 2024, when AI-assisted development was at an earlier stage of adoption. Despite substantial advances in AI capabilities since then, contemporary industry data report a 75.5\% increase in complexity-adjusted pull request throughput over four quarters alongside largely unchanged production stability metrics and a small, non-significant upward shift in change failure rate \cite{dx2026q3impact}. Maintaining stable failure rates while substantially increasing throughput is itself a noteworthy achievement, although improvements in software quality have not clearly accompanied these increases in output.

While these studies measure different aspects of quality, they motivate an important question: whether our ability to produce code using AI is advancing faster than our ability to ensure its quality. Our AI-related findings provide a historical baseline for future longitudinal and artifact-based studies of this relationship.

\subsection{Implications for Agentic Software Engineering}

As AI agents assume greater responsibility for software implementation, verification strategies must extend beyond immediate functional correctness. Code that successfully completes an assigned task may nevertheless introduce challenges for the broader engineering organization if it is difficult to understand, maintain, reuse, or test. Our findings provide empirical insight into which dimensions of quality warrant consideration when developing such verification strategies.

Recent research emphasizes the importance of developing human judgment alongside AI capabilities \cite{choudhuri2026boldly}, delegating work that can be verified while retaining human accountability \cite{choudhuri2026guidelines}, and preserving software understanding as code generation accelerates \cite{sarma2026y2k}. Our findings complement these arguments by highlighting the multidimensional and collective nature of the code quality that developers must evaluate.

For engineering teams, a practical implication is to make quality expectations explicit before delegating implementation work to agents and to incorporate those expectations into verification practices. Beyond verifying functional correctness, teams might assess whether a contribution can be understood by developers unfamiliar with its implementation, whether its behavior can be independently tested, and whether it can be safely modified or extended. Such evaluations should complement, rather than replace, established requirements for security, reliability, and performance.

Quality assessment should also extend upstream. The CAFE(S) framework identifies five dimensions of high-quality agent context \cite{houck2026cafes}, while Agent Experience (AX) provides an approach to assessing context health through agent session transcripts \cite{fu2026ax}. Together, these complementary perspectives motivate assessing quality throughout the development process: the inputs provided to agents, the context-related challenges encountered during their work, and the resulting software. Future research should investigate how these forms of quality interact and how their relationships with engineering outcomes evolve as software development becomes increasingly agentic.
\section{Limitations}

\paragraph{External Validity.} The majority of respondents came from a single large technology company, limiting the generalizability of our findings. However, developers within this organization work across diverse products, technical domains, and development practices. Internal recruitment was geographically restricted to the United States. Our smaller external sample provides additional perspectives but was recruited through professional networks rather than random sampling. Both samples may be subject to response bias, particularly among developers with strong opinions about code quality, productivity, or AI.

\paragraph{Construct Validity.} Our study examines perceived code quality and engineering outcomes rather than objective measures derived from software artifacts or telemetry. While these perceptions are valuable in understanding developers' experiences, we cannot establish the extent to which they correspond to actual software quality or productivity. Furthermore, our measures of team and organizational outcomes represent individual respondents' perceptions rather than independently measured collective outcomes. Differences between self-rated and team-rated code quality may reflect differences in familiarity, scope, or actual quality, rather than self-enhancement bias alone. Additionally, asking respondents to evaluate ``the code you write'' alongside ``the code your team writes'' may have introduced a contrast effect, prompting some developers to interpret team code as teammates' code excluding their own contributions.

We did not collect demographic information such as race, gender, or age, limiting our ability to examine differences across identity groups. Prior research has identified biases in peer evaluations of software contributions \cite{terrell2017gender} and perceptions of AI usage \cite{acar2025hidden}, which warrant further investigation in the context of code quality assessment.

\paragraph{Internal Validity.} The cross-sectional nature of our study precludes causal inference. Observed relationships may be influenced by unmeasured factors, including developer experience, codebase complexity, and organizational practices. Because both quality perceptions and engineering outcomes were measured using self-reports within the same survey, common-method bias may also influence the observed associations. Developers who regularly use AI may differ systematically from those who do not. Additionally, questions about team AI adoption were presented only to regular AI users, potentially introducing selection bias.

\paragraph{Conclusion Validity.} Although our sample supports exploratory analysis, smaller subgroups, particularly infrequent AI users, limit statistical power. The absence of statistically significant associations should not be interpreted as evidence of equivalence or the absence of meaningful relationships. Furthermore, observed differences between correlation coefficients were not formally tested, and aggregating quality dimensions into latent factors may obscure meaningful variation between individual attributes. Our findings should therefore inform, rather than establish, a definitive ranking of quality dimensions.

\paragraph{Temporal Validity.} The survey was conducted in August 2024, before the widespread adoption of contemporary autonomous coding agents. Consequently, our findings concerning AI usage reflect an earlier stage of AI-assisted development and should not be generalized directly to current tools or workflows. While the broader challenges of defining and evaluating code quality remain relevant, further research is needed to establish whether the observed relationships between quality perceptions and engineering outcomes persist as software authorship becomes increasingly agentic.
\section{Conclusion}

Our study provides empirical evidence that perceived code quality is multidimensional and relates differently to engineering outcomes depending on the quality attribute and level of analysis. Perceptions of team code quality were associated with a broader range of outcomes than perceptions of individual code quality, while developers consistently rated their own contributions more favorably than those of their teams. As AI agents assume greater responsibility for software implementation, understanding and verifying the quality of contributions that developers did not personally author becomes increasingly important. Although our findings concerning AI usage reflect an earlier stage of adoption, our broader findings provide an empirical foundation for developing multidimensional quality assessment and verification practices. As our capacity to produce software continues to grow, ensuring its quality requires looking beyond immediate functional correctness to the needs of the individuals, teams, and organizations responsible for its long-term success.

\section*{Declaration of Generative AI Use}
During the preparation of this manuscript, the authors used OpenAI's ChatGPT to assist with editing and formatting, conversion to LaTeX, reference verification, replication of statistical analyses, and recreation of figures using the original survey data and analysis code. The authors retain full responsibility for the accuracy, integrity, interpretations, and conclusions of this work.

%%
%% The acknowledgments section is defined using the "acks" environment
%% (and NOT an unnumbered section). This ensures the proper
%% identification of the section in the article metadata, and the
%% consistent spelling of the heading.
\begin{acks}
We would like to thank all our survey respondents for providing their perspective. We'd like to thank Javier Hernandez and Ryan Bouchard for sharing their expertise with us. We'd also like to thank the entire EngThrive team for their support.
\end{acks}

\bibliographystyle{ACM-Reference-Format}
\bibliography{all_files/bibliography}

\end{document}